\documentclass[%
 reprint,
 superscriptaddress,
 amsmath,amssymb,
 aps,
 prd,
]{revtex4-1}

\usepackage{dcolumn}% Align table columns on decimal point
\usepackage{epsfig}
\usepackage{subfigure}
\usepackage{bm}% bold math
\usepackage{breakurl}
\usepackage{enumitem}
\usepackage{mdframed}

\newcommand\fig[1]     {Fig.\,{\ref{#1}}}
\usepackage{color}

\newcommand{\beq}{\begin{equation}}
\newcommand{\eeq}{\end{equation}}
\newcommand{\bea}{\begin{eqnarray}}
\newcommand{\eea}{\end{eqnarray}}
\newcommand\eq[1]     {(\ref{#1})}

\begin{document}

\title{The sine-Gordon model at fixed dimensionless temperature \\ 
and the sign-switching $\Lambda_{\rm s}$ cosmology}

\author{I.~G.~M\'ari\'an}
\affiliation{HUN-REN Atomki, P.O.Box 51, H-4001 Debrecen, Hungary} 
\affiliation{University of Debrecen, Institute of Physics, P.O.Box 105, H-4010 Debrecen, Hungary}

\author{E.~N.~Nyergesy}
\affiliation{University of Debrecen, Institute of Physics, P.O.Box 105, H-4010 Debrecen, Hungary}

\author{J.~J.~Fl\'orez Rodas} 
\affiliation{University of Debrecen, Institute of Physics, P.O.Box 105, H-4010 Debrecen, Hungary}

\author{A.~Trombettoni}
\affiliation{Department of Physics, University of Trieste, Strada Costiera 11, I-34151 Trieste, Italy}
\affiliation{CNR-IOM DEMOCRITOS Simulation Center, Via Bonomea 265, I-34136 Trieste, Italy}

\author{I.~N\'andori}
\affiliation{University of Miskolc, Institute of Physics and Electrical Engineering, H-3515, Miskolc, Hungary}
\affiliation{HUN-REN Atomki, P.O.Box 51, H-4001 Debrecen, Hungary} 

\date{\today}

\begin{abstract}
Motivated by observational data, the standard model of cosmology had been extended recently 
by a sign switching cosmological constant $\Lambda_s$. A way to understand such approach was provided
by a thermal Renormalization Group (RG) approach for asymptotically safe quantum gravity. In this work 
we test this thermal RG method on the two-dimensional sine-Gordon (SG) model with the goal of exploring 
the analogy with the $\Lambda_{\rm s}$ cosmology. It is well know that at zero-temperature the SG model 
undergoes a topological (quantum) phase transition and that at fixed, finite temperature -- where the 
time-like dimension is compactified forming a circle with a radius $R = 1/T$ in natural units --  due to the 
Mermin-Wagner-Coleman theorem the model does not have a phase transition. We show that if the radius 
is not kept constant but scales with the momentum $k$ over the thermal RG flow, by fixing the dimensionless 
temperature $\tau = T/k$ the SG model has a phase transition. We draw an analogy between the two phases 
of the SG model and the asymptotically safe quantum gravity with a sign change of the cosmological constant. 
The analogy is further discussed in its similarities and differences.
\end{abstract}

\maketitle

%===============
\section{Introduction} 
%===============
One of the simplest and most economical extensions of the standard model of cosmology is the 
$\Lambda_s$CDM model (and its variants) in which the cosmological constant $\Lambda$ is replaced 
by a sign switching one $\Lambda_s$, i.e. $\Lambda \to \Lambda_s = \Lambda_{s0} \, \text{sgn}[z_\dagger - z]$, 
where $\Lambda_{s0} >0$ and $z_\dagger$ denotes the redshift at which the cosmological constant switches 
sign \cite{lambdaS_cosmo_1, lambdaS_cosmo_2,lambdaS_cosmo_3}. This model can be used to account for the 
$H_0$ tension \cite{Hubble_1, Hubble_2, Hubble_3} and the $S_8$ discrepancy \cite{S8_1, S8_2, S8_3}. One can 
predict a $z_\dagger$ value in agreement with CMB+BAO data \cite{lambdaS_cosmo_4,lambdaS_cosmo_5}. 

Additional attempts achieving the anti-de Sitter (AdS) -- de Sitter (dS) transition include considering 
two interacting dark energy fluids \cite{Sign_switch_1}, taking running Barrow entropy into account 
\cite{Sign_switch_2}, and examining quintessence fields with a negative cosmological constant 
\cite{Sign_switch_3}. Another example for the AdS--dS transition is given in \cite{AdS_dS_1}
where the generalization of the Hawking-Page phase transition \cite{Hawking_1983} is used. The 
hypothetical AdS--dS transition is strongly influenced by the AdS Swampland conjecture 
\cite{Swampland_1,Swampland_2,Swampland_3} because the logarithmic dependence ($-\log |\Lambda|$) 
makes it impossible to cross the $\Lambda =0$ barrier at zero temperature \cite{AdS_dS_2, AdS_dS_3}. 
However, it was argued and shown in \cite{AdS_dS_2} that at finite temperature the
number of light particles can change, making the sign switch possible.

Further extensions for the $\Lambda$CDM model were constructed, e.g. the so called 
Dynamical Dark Energy (DDE) models \cite{DDE_1,DDE_2,DDE_3,DDE_4,DDE_5,DDE_6} which can 
improve the joint consistency of supernova and BAO data. The sign switching $\Lambda$ models 
possess a constant $\omega = -1$ equation of state parameter, thus in a DDE scenario one would need 
an extended model to account for the change in $\omega$. However, in \cite{DDE_6} the possibility
whether the same data-driven preference for a decreasing dark energy density could be realized more 
naturally in sign-changing scenarios was discussed.

If from one side the $\Lambda_s$CDM model is a promising candidate for a viable extension the 
standard model of cosmology, for recent progress see 
\cite{lambdaS_cosmo_6,lambdaS_cosmo_7,lambdaS_cosmo_8,lambdaS_cosmo_9,lambdaS_cosmo_10,lambdaS_cosmo_11},
from the other the sign flip of $\Lambda_s$ is introduced {\em ad hoc}, 
which motivates the search for a mechanism (or a phase transition) that arises naturally within a 
microscopic model. In the recent works \cite{thermal_rg_as_gravity,plb_new} it was shown that a 
modified thermal Renormalization Group (RG) study of the Einstein-Hilbert truncated Asymptotically 
Safe (AS) quantum gravity at high temperatures results in a negative cosmological constant while turns 
it into a positive parameter for low temperatures and that this result holds for generic AS gravity models. 
Given the relevance of AS quantum gravity models for cosmology (for recent reviews 
see \cite{AS_grav_1,AS_grav_2}), the sign change of the cosmological constant with a negative 
(positive, respectively) sign for large (small) temperature can be used as a natural explanation for 
supporting $\lambda_s$ models.

A key point of \cite{thermal_rg_as_gravity,plb_new} is that a finite, dimensionless temperature
$\tau$ is proposed in place of the $T$-temperature. In RG spirit, the temperature scales with the 
momentum $k$ over the thermal RG flow, so that the dimensionless temperature is defined as 
$\tau = T/k$. A first check of this new, modified thermal RG approach has done by considering a 
$\phi^4$ scalar field theory \cite{thermal_rg_qpt_cpt} (see as well Appendix \ref{app}). Here our 
approach is two-fold: From one side, to test the thermal FRG with the fixed dimensionless temperature 
$\tau$ for a $1+1$ model, the sine-Gordon (SG) model, which (unlike the $\phi^4$ model considered 
in \cite{thermal_rg_qpt_cpt}) does not have a phase transition at fixed temperature $T$. From the other, 
we intend to explore the analogies and differences of the SG transition and model with the 
sign-changing of the cosmological model $\Lambda_s$.

It is well known that the $\phi^4$ Quantum Field Theory (QFT) has phase transitions between $2 \leq d \leq 4$, 
and that ths SG periodic scalar model has non-trivial phase structure only in $d=2$ dimensions. In the finite
temperature extension of QFT in $d=2$ the time-like dimension is compactified forming a circle with a 
radius $R$ which is proportional to the inverse temperature: $R = 1/T$ (in natural units). Therefore in 
two-dimensions a QFT becomes essentially 1-dimensional since the space-time  has a cylindric geometry 
with a finite radius but with infinite length. Due to the Mermin-Wagner-Coleman theorem, the SG model 
does not have phase transitions at finite temperature $T$. However, if the radius is {\em not} kept constant 
but scales over the thermal RG flow  and sent to infinity in the infrared limit, i.e., when the RG scale goes 
to zero, $k \to 0$, (which is the case for our recently introduced thermal RG method) the two-dimensional 
QFT may have a phase transition, as discussed in the following and in Appendix \ref{app}. Thus, the SG 
theory represents an excellent toy model to test the thermal RG method based on the dimensionless 
temperature $\tau$ and to discuss its relevance for applications to the $\Lambda_s$ cosmological model.

%===============
\section{Finite temperature $T$ and finite dimensionless temperature $\tau$} 
%===============
The thermal extension of a zero-temperature $1+1$ QFT is obtained by introducing an upper bound on the 
(imaginary) time-like dimension which is equivalent to consider the QFT on a cylinder (by using euclidean 
metric) with the radius $R$ in the time-like dimension which plays the role of the inverse temperature: 
$$T = 1/R,$$ by using natural units in which $c = \hbar = k_B = 1$. This procedure is well understood 
and applied in variety of physical systems \cite{kapusta,negele,sachdev}. 

In this section we discuss from different point of views the combination of finite temperature QFT and the 
RG method may. Without any quantum corrections, dimensionful couplings are always chosen to be constant 
over the RG transformations. Correspondingly, dimensionless couplings without quantum corrections have a 
trivial RG scaling. However, couplings cannot be measured directly in contrast to the temperature which 
has a physical meaning. So, a natural question is to ask whether the dimensionful or dimensionless 
temperature must be kept constant over the (thermal) RG flow. 

\begin{figure}
\centering
\includegraphics[width=\linewidth]{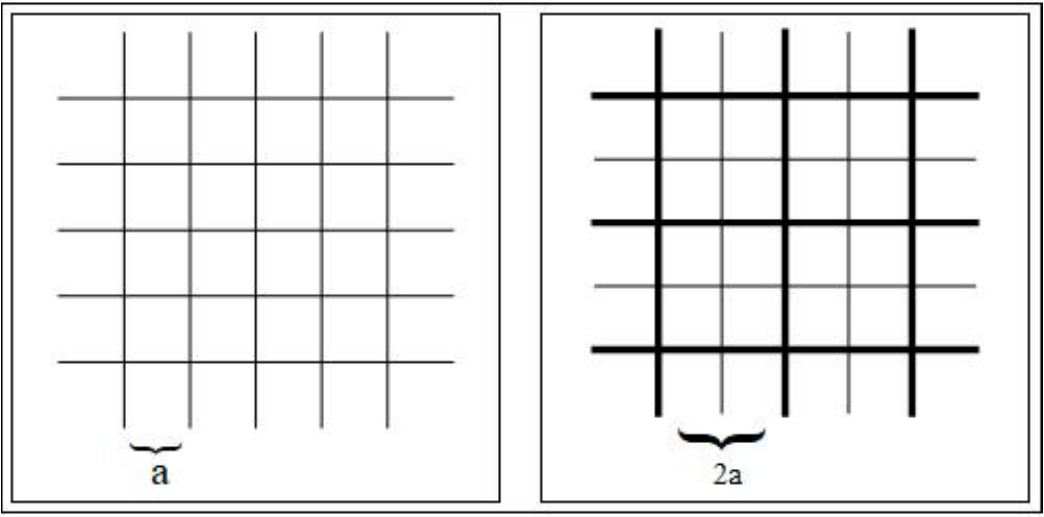}
\caption{
Blocking procedure of the RG method at zero-temperature.}
\label{fig1} 
\end{figure}

\begin{figure}
\centering
\includegraphics[width=\linewidth]{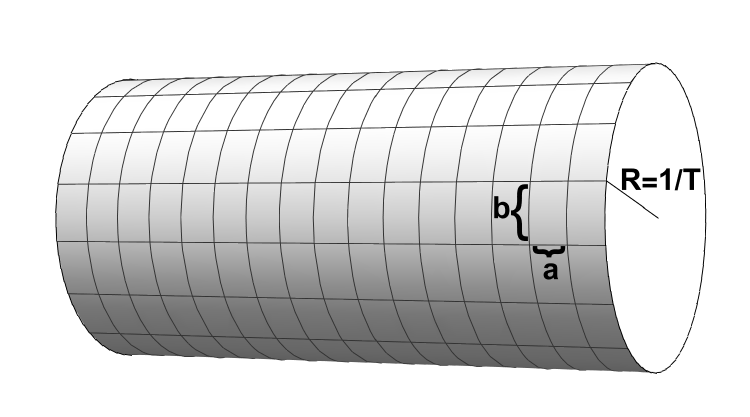}
\caption{
Blocking procedure of the RG method at finite-temperature where $R = 1/T$.}
\label{fig2} 
\end{figure}

The non-perturbative, i.e., Wilson-type RG method, is based on the concept of coarse-graining
which can be implemented by the RG scale transformation \cite{wilson}. To do this, let us assume to 
have a spin model defined on a 2-dimensional square lattice with a lattice space $a$, see the left panel 
of \fig{fig1} and the coarse-grained spin is defined by turning 2x2 blocks of spins into a single one which 
results in a new lattice space $a' = 2 a$, see the right panel of \fig{fig1}. 
%
% Fig 1
%
If one keeps a dimensionful quantity (which does not receive any quantum corrections) unchanged 
over this blocking procedure, e.g. $L = 10 a = 5 a'$ it generates a scaling: the "length" of $L$ in terms 
of the lattice space is changed but this change is non-physical. To avoid such non-physical scaling, the 
dimensionful quantity must scale from $L$ to $L'$ resulting in $L/a = L'/a' = 10$. Thus, the corresponding 
dimensionless quantity, $L/a$ is kept constant over the blocking procedure. Now, if this general procedure 
is applied at finite temperature, one has to perform it on a cylinder, see \fig{fig2}.
%
% Fig 2
%
Since the radius of the cylinder (which does not receive any quantum corrections) is a dimensionful 
quantity it must scale while keeping the ratio $R'/a' = R/a$ constant. This means that -- in the RG scheme -- 
the temperature parameter must scale, too. Changing from the coordinate to momentum space by using 
$a \sim 1/k$, one finds
\beq
\label{relation_tau}
T \equiv k_T = \tau k
\eeq
where $\tau$ is a dimensionless quantity which kept constant over the RG transformation.

The meaning of $\tau$ is that it relates the parameter $T$ and the RG scale $k$. In this approach, 
$k_T$ and $k$ serve as the running cutoff  for thermal and quantum fluctuations, respectively. In 
order to get physical observables the momentum cutoff $k$ must be taken in the limit $k\to 0$ in 
the Wilsonian RG. This means that  one has to identify $\tau$ as the dimensionless temperature 
and look for thermal phase transitions of a QFT in terms of $\tau$. 
This concept has been introduced in \cite{thermal_rg_cosmo,thermal_rg_as_gravity,plb_new}
with in mind cosmological applications and it has been used to construct the so called quantum and 
thermal phase diagram of $\phi^4$ model in lower dimensions \cite{thermal_rg_qpt_cpt}. The relation 
\eq{relation_tau} is needed to have fixed point solutions of RG equations.

Let us note, that the usual thermal extension of Wilsonian or Functional Renormalization Group (FRG)
is based on Ref.~\cite{rg_dimful_T_1} where the dimensionfull parameter $T$ is kept constant over the 
RG flow, so, by using our notation, $\tau_k$ has a trivial (non-vanishing) dependence on the RG scale $k$. 
In this approach, the thermal FRG flow equations has no fixed point solutions but one can identify 
pseudo-fixed points.

In this work we explore the possibility of the use of the constant dimensionless temperature
with the relation \eq{relation_tau} and consider whether a phase transition can be observed 
for the SG scalar field theory where the self-interaction is given by a periodic function 
$\cos(\beta \phi)$ where  $\beta$ is the frequency parameter. In $d=2$ dimensions the field carries 
no dimension, so $\beta$ is dimensionless. Thus, it represents an excellent toy model to study the 
applicability of the relation \eq{relation_tau}. While it is well known that the SG model has no 
phase transitions in terms of the dimensionful temperature $T$, we will argue that it undergoes a 
topological phase transition in terms of the dimensionless temperature $\tau$. We determine the 
dependence of the critical frequency at which the phase transition occurs as a function of the
dimensionless temperature, 
i.e., $\beta_c^2(\tau)$.

The SG model is known to play an important role in $d=2$ dimensions in many areas of physics, 
such as one-dimensional \cite{sg_appl_1}, quasi-dimensional \cite{sg_appl_2,sg_appl_3} systems, 
ultra-cold atoms \cite{sg_appl_4,sg_appl_5,sg_appl_6,sg_appl_7,sg_appl_8}, quantum circuits 
\cite{sg_appl_9}, spin chains \cite{sg_appl_10} and in the study of strong-weak coupling duality 
\cite{sg_appl_11,sg_appl_12}. In addition to that, due to the integrability of the SG model one can 
determine its exact S-matrix \cite{sg_appl_13,sg_appl_14}, its form factors  \cite{sg_appl_18}, 
exact zero-temperature expectation values of local fields \cite{sg_appl_19,sg_appl_20} and its 
thermodynamics via the thermodynamic Bethe ansatz \cite{sg_appl_15}. The study of SG
model at finite $T$ has been carried out for several interesting quantities,
including form factors \cite{sg_appl_21,sg_appl_22} and  
expectation values and correlation functions \cite{sg_appl_23}.

%===============
\section{Thermal RG equation} 
%===============
In this work, we plan to map out the phase diagram of the SG model at finite temperature,
with a fixed dimensionless temperature $\tau$. The SG model has the following RG 
scale-dependent effective Lagrangian \cite{sg_coleman},
\beq
\label{sg}
{\cal{L}} = \frac{1}{2} z_k \partial_\mu \phi \partial^\mu \phi + V_k(\phi), \,\,\,\,\,
V_k(\phi) = u_k \cos(\beta \phi)
\eeq
where the RG scale dependence is encoded in the couplings, i.e., the field independent
wave function renormalization $z_k$ and the Fourier amplitude $u_k$. At local potential
approximation the 
wave function renormalization is considered scale independent, i.e., $z_k \equiv 1$.
At the next-to-leading order of the gradient expansion, referred to as LPA',
$z_k$ is assumed to depend on the RG scale $k$. The SG model \eq{sg} is known to
undergo a topological,
i.e., Berezinski-Kosterlitz-Thouless (BKT) type phase transition in $d=2$ dimensions
\cite{ktb1,ktb2} and the critical frequency $\beta_c^2 = 8\pi$ separates the ordered and 
disordered phases of the model. The critical frequency can be obtained by the linearised 
RG equations around the Gaussian fixed point ($V_k(\phi) = 0$) both at LPA and LPA' 
its value does not depend on the choice of the regulator function of the RG method 
\cite{d2_sg,d2_sg_prl}. Since the zero-temperature limit of the thermal RG method suffers 
from problems \cite{thermal_rg_qpt_cpt}, in particular its linearised form around the Gaussian 
fixed point does not reproduce the correct zero temperature linearised flow equations, the
SG model represents an excellent toy model to study this problem.

The RG equation for the effective action $\Gamma$ at zero-temperature is formulated in Euclidean 
spacetime \cite{eea_rg} and reads as
\begin{eqnarray}
\label{erg}
k \partial_k \Gamma_k[\phi] = \frac{1}{2} 
\int \frac{d^d p}{(2\pi)^d} \,
\frac{k \, \partial_k R_k(p)}{R_k(p) + \Gamma^{(2)}_k[\phi]}, 
\end{eqnarray}
where $\Gamma_k[\phi]$ is the running effective action with its Hessian $\Gamma^{(2)}_k[\phi]$
and $k$ is the running momentum cutoff (i.e., the RG scale) and $R_k(p)$ is an infrared cutoff
regulator function, see e.g. \cite{Gi2006}.
Although the explicit form of the $R_{k}$ regulator function is not fixed, the solution of the 
exact Wetterich RG equation \eq{erg} is independent of the particular choice of $R_{k}$ in 
the low-energy limit $k\to 0$  \cite{litim_pawlowski}. Once approximations have been used, 
the solution depends on the regulator function, thus the regulator-dependence is a serious 
drawback of the method, so the search for optimization methods is an active research field, 
see e.g.,~Ref.~\cite{braun_opt} and it has been studied for SG type models, too 
\cite{d2_sg,d2_sg_prl,jpg_polchinski,jpg,jpg_perturb_nonperturb,prd_opt,css}.

In order to handle the RG equation \eq{erg} one has to use approximations. In the so called gradient 
expansion, the running effective action is expanded in terms of the derivatives of the field 
\bea
\label{lpa}
&\mbox{LPA:}& \hskip 0.5cm 
\Gamma_k[\phi] = \int d^d x \left[\frac{1}{2} \partial_\mu \phi \partial^\mu \phi + V_k(\phi) \right] \\
\label{lpa'}
&\mbox{LPA':}& \hskip 0.5cm 
\Gamma_k[\phi] = \int d^d x \left[\frac{z_k}{2}  \partial_\mu \phi \partial^\mu \phi + V_k(\phi)\right] 
\eea
where at the leading order (LPA) the RG scale-dependence is entirely encoded in the potential, 
while at next-to-leading order (LPA') one takes into account the field-independent wave function 
renormalization, too.

The Wetterich equation \eq{erg} can be extended for finite temperatures in the framework of 
statistical field theory which requires the modification of the imaginary time $\tilde t$ integral 
$\int d^dx \to \int_0^\beta d\tilde t \int d^{d-1}x$ where $\beta = 1/T$ and $T$ is the temperature 
parameter. As a result, the momentum integral with respect to the imaginary time is modified 
\beq
\label{matsubara}
\int d^dp \to T \sum_{\omega_n} \int d^{d-1}p
\eeq
by using Matsubara frequencies where the summation is performed over these discrete imaginary 
frequencies; for bosonic degrees of freedom it is $\omega_n = 2 \pi n T$.

%===============
\subsection{Local Potential Approximation} 
%===============
The zero-temperature RG equation \eq{erg} at LPA is written as
\begin{eqnarray}
\label{lpa_erg}
%&\mbox{LPA:}& \hskip 0.5cm  
k \partial_k {V_k(\phi)} =  \frac{1}{2} \int_{-\infty}^{\infty}  \frac{d^d p}{(2\pi)^d} \, 
\frac{k\partial_k R_k}{R_k + p^2 + V''_k(\phi) } \,,
\end{eqnarray}
with $V''_k = \partial^2_\phi V_k$ and then eq.~\eq{lpa_erg} can be extended for finite 
temperatures by using \eq{matsubara}.  

Then, one has to assume that the regulator function is independent of the Matsubara 
frequency, but othervise the same as for the zero-temperature case where the following 
major types of regulator functions can be mentioned \cite{Litim2000,wh_rg,eea_rg},
\begin{eqnarray}
\label{litim_reg}
& \mbox{Litim:}& \qquad 
 R_k(p)= p^2 \left( \frac{k^2}{p^2} -1 \right)  \Theta\left(1- \frac{p^2}{k^2}\right) \\
 \label{sharp_reg}
& \mbox{Sharp:}& \qquad 
 R_k(p) = p^2  \left(\frac{1}{\Theta(p^2/k^2-1)} -1\right) \\
 \label{pow_reg}
& \mbox{Power-law:}& \qquad 
 R_k(p) = p^2 (k^2/p^2)^b
\end{eqnarray}
where $\theta(y)$ is the Heaviside step function. So, in the thermal RG approach the
above regulators are used but with their frequency independent forms. 
Once approximations are used, the concrete form of the RG equation start to depend 
on the particular choice of the regulator function. For example, the use of the Litim 
regulator results in,
\begin{eqnarray}
\label{thermal_opt_rg}
&\mbox{Litim:} \qquad& k\partial_k V_k(\phi)  = \frac{2 \alpha_{d-1}}{d-1} \, k^{d+1}   \\
&&\coth{\left(\frac{\sqrt{k^2+ V''_k(\phi)}}{2T}\right)} \frac{1}{2\sqrt{k^2+ V''_k(\phi)}} \,,
 \nonumber 
\end{eqnarray}
where $\alpha_d = \Omega_d/(2(2\pi)^d)$ and $\Omega_d = 2 \pi^{d/2}/\Gamma(d/2)$ 
is the d-dimensional solid angle. The above thermal RG equation is well-known, see e.g., 
Ref.~\cite{thermal_rg_phi4}. Another example is the sharp cutoff regulator where one finds,
\begin{eqnarray}
\label{thermal_sharp_rg}
&\mbox{Sharp:}  \qquad&  k\partial_k V_k(\phi) = - \alpha_{d-1} \, k^{d-1} 2 T \\
&&\ln \left[ \rm{csch} \left( \frac{k}{2 T} \right) \sinh \left( \frac{ \sqrt {k^2 + V''_k(\phi)}  }{2 T} \right) \right] \,,
 \nonumber 
\end{eqnarray}
which is given in \cite{thermal_rg_qpt_cpt}. Let us note that thermal RG equations 
\eq{thermal_opt_rg} and \eq{thermal_sharp_rg} are obtained by substituting 
frequency-independent regulators into \eq{lpa_erg} with the extension to finite 
temperatures by using \eq{matsubara} where the momentum integrals and the 
summation are performed analytically. 

As a final step one has to relate the temperature parameter $T$ to a momentum 
scale. As we argued, instead of the usual choice where one one relates $T$ to a
fixed momentum, we use the relation \eq{relation_tau}, i.e,  $T \equiv k_T = \tau k$. 
Then one finds the following modified thermal RG equations,
\begin{eqnarray}
\label{thermal_opt_rg_k}
&\mbox{Litim:} \qquad& k\partial_k V_k(\phi)  = \frac{2 \alpha_{d-1}}{d-1} \, k^{d+1}   \\
&&\coth{\left(\frac{\sqrt{k^2+ V''_k(\phi)}}{2\tau k}\right)} \frac{1}{2\sqrt{k^2+V''_k(\phi)}} \,,
 \nonumber 
\end{eqnarray}
which was introduced in Ref.~\cite{thermal_rg_cosmo} and
\begin{eqnarray}
\label{thermal_sharp_rg_k}
&\mbox{Sharp:}  \qquad&  k\partial_k V_k(\phi) = - \alpha_{d-1} \, k^{d} 2 \tau  \\
&&\ln \left[ \rm{csch} \left( \frac{1}{2 \tau} \right) \sinh \left( \frac{ \sqrt {k^2 + V''_k(\phi)}  }{2 \tau k} \right) \right] \,,
\nonumber
\end{eqnarray}
which was given in Ref.~\cite{thermal_rg_qpt_cpt}.

%===============
\subsection{The zero-temperature limit} 
%===============
In Ref.~\cite{thermal_rg_qpt_cpt} some issues of the zero-temperature limit have been studied.
The essence of this problem is the following. The finite-temperature formalism requires a 
frequency independent regulator which does not regulate the Matsubara sum, i.e., there is no 
upper bound for the summation which is not true for the zero-temperature case where momentum 
integrals, including the imaginary time direction, are performed by the usual, frequency-dependent 
regulator functions \eq{litim_reg}, \eq{sharp_reg}, \eq{pow_reg}. The frequency-dependent regulator
leads to cylindrically, the frequency independent regulator results in spherically symmetric geometry 
\cite{cylindrical_symm_1,cylindrical_symm_2}. Thus, the zero-temperature limit of the RG equations 
\eq{thermal_opt_rg}, \eq{thermal_sharp_rg} and  \eq{thermal_opt_rg_k}, \eq{thermal_sharp_rg_k} 
may differ from their counterparts at zero temperature.

For example, the thermal RG equations \eq{thermal_opt_rg} and \eq{thermal_opt_rg_k} with the
Limit regulator have the following (identical) form in the zero-temperature limit
\bea
\label{opt_T}
{\rm T \to 0:} \hskip 0.5cm
k\partial_k V_k(\phi) &=& \frac{2 \alpha_{d-1}}{d-1} \frac{k^{d+1} }{2\sqrt{k^2+V''_k(\phi)}} \nonumber \\
&\approx&  - \frac{\alpha_{d-1}}{2(d-1)} k^{d-2}  V''_k(\phi)
\eea
which is not identical to the zero-temperature counterpart
\bea
\label{opt}
{\rm T=0:} \hskip 0.5cm
k\partial_k V_k(\phi) &=& \frac{2 \alpha_d}{d} \, \frac{k^{d+2}}{k^2+V''_k(\phi)} \nonumber \\
&\approx&  - \frac{2\alpha_{d}}{d} k^{d-2} V''_k(\phi)
\eea
where the frequency-dependent Litim regulator is used to perform the momentum integrals
of \eq{lpa_erg} and  the situation is similar for the sharp cutoff case. What is even more 
problematic, the linearised form of the thermal RG equation in the $T\to 0$ limit and the 
corresponding $T=0$ linearised RG flow equation are different, thus, the scaling behaviour 
around the Gaussian fixed point are different. 

However, the dimension $d=2$ is special. Since $\alpha_1 =1/(2\pi)$, $\alpha_2 =1/(4\pi)$,
one finds that the constants of the linearised RG equations \eq{opt_T} and \eq{opt} are the 
same in $d=2$ dimensions, i.e., $\alpha_1/2 = \alpha_2$ which results in the following 
linearised RG equation (which is the same for any choice of the regulator function),
\bea
\label{lin}
{\rm d=2:} \hskip 0.5cm
k\partial_k V_k(\phi) \approx  - \frac{1}{4\pi} V''_k(\phi)
\eea
which has very important consequences for the SG model.

%===============
\subsection{Thermal RG flow} 
\begin{figure}
\centering
\includegraphics[width=\linewidth]{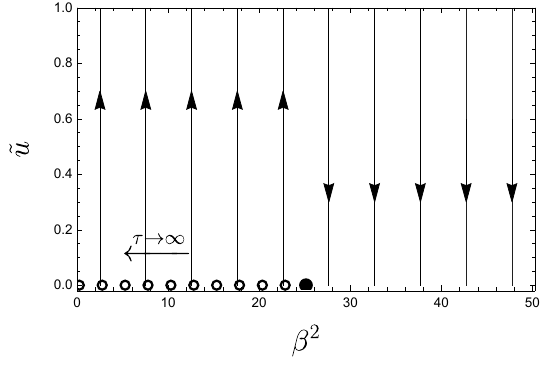}
\caption{
Thermal RG flow diagram of the sine-Gordon model in $d=2$ dimensions at LPA. White
(empty) circles show how the position of the Coleman fixed point (black full circle) 
changes with $\tau$.}
\label{fig3} 
\end{figure}

%===============
Let us rewrite the linearised RG flow equation \eq{lin} in terms of dimensionless quantities.
In $d=2$, the scalar field has no dimension, so the frequency $\beta$ of the SG model 
\eq{sg} is dimensionless, too. Thus, one finds the following relations between the 
dimensionful and dimensionless (denoted by tilde superscript) quantities: in general,
$V_k(\phi) = k^2 \tilde V_k(\phi)$ in specific for the SG model, $u_k = k^2 \tilde u_k$. This 
results in the following linearised RG equation at zero-temperature,
\bea
\label{lin_dimless}
(2+ k\partial_k) \tilde V_k(\phi) \approx  - \frac{1}{4\pi} \tilde V''_k(\phi).
\eea
Substituting the SG dimensionless potential $\tilde V_k(\phi) = \tilde u_k \cos(\beta \phi)$
into \eq{lin_dimless} one finds the linearised flow equation for the Fourier amplitude,
\bea
\label{lpa_sg_flow}
k\partial_k \tilde u_k =  \left(\frac{\beta^2}{4\pi} - 2 \right) \tilde u_k
\eea
from which one can read of the critical frequency $\beta^2_c = 8\pi$ which separates the 
two phases of the model. Indeed, the Fourier amplitude $\tilde u_k$ for $\beta^2 < \beta^2_c$
is an increasing (relevant), for $\beta^2 > \beta^2_c$ a decreasing (irrelevant) coupling in 
the infrared (IR) limit, i.e., for $k \to 0$. Since the frequency is constant (does not depend
on the RG scale), the RG trajectories are vertical lines, see \fig{fig3} where the arrows show 
the direction of the flow i.e., the IR limit. 
%
% Fig 3
%
It is clear from \eq{lpa_sg_flow} that at zero temperature, the critical frequency is 
$\beta^2_c = 8\pi$, see the black full circle on \fig{fig3}, so, one finds vertical lines with 
upward arrows for $\beta^2 < 8\pi$ and with downward arrows for $\beta^2 > 8\pi$. 
It is important to note that the value of the critical frequency is known to be independent
of the choice of the regulator functions at zero temperature, i.e., it does not depend on
the particular forms of \eq{litim_reg}, \eq{sharp_reg}, or \eq{pow_reg}. In addition, the
zero temperature limit of the linearised thermal RG is independent of the particular 
choice of the regulator, and always results in \eq{lin}, i.e., the value of the critical 
frequency in the zero temperature limit is always $\beta^2_c = 8\pi$.

As a next step let us consider the change of the Coleman fixed point, i.e., the critical
frequency $\beta^2_c$ with respect to the dimensionless parameter $\tau$ which 
plays the role of the temperature. In order to obtain the temperature dependence, 
i.e., to derive $\beta^2_c (\tau)$ one has to investigate the linearised thermal RG 
equation at finite temperatures ($\tau \neq 0$) which reads as 
\bea
\label{lin_thermal_litim}
{\rm Litim:} \hskip 0.4cm
k\partial_k V_k(\phi) &\approx&   \frac{1+\tau \sinh(\frac{1}{\tau})}{1-\cosh(\frac{1}{\tau})}
\frac{V''_k(\phi)}{4\pi \tau} \\
{\rm \longrightarrow} \hskip 0.5cm 
k\partial_k \tilde u_k &=& 
\left(-\frac{1+\tau \sinh(\frac{1}{\tau})}{1-\cosh(\frac{1}{\tau})}\frac{\beta^2}{4\pi\tau} - 2 \right) \tilde u_k \nonumber \\
\label{thermal_beta}{\rm \longrightarrow} \hskip 0.5cm 
\beta^2_c (\tau) &=& - 8\pi \tau \frac{1-\cosh(\frac{1}{\tau})}{1+\tau \sinh(\frac{1}{\tau})}
\eea
where the thermal RG equation \eq{thermal_opt_rg_k} is linearised around the Gaussian 
fixed point and the field-independent term is dropped. In the zero temperature limit, i.e., 
for $\tau \to 0$, the linearised thermal equation \eq{lin_thermal_litim} reduces to \eq{lin} 
which is its zero temperature counterpart. From \eq{lin_thermal_litim} one can derive the 
linearised thermal flow equation for the dimensionless Fourier amplitude $\tilde u_k$. 
Then, $\beta^2_c (\tau)$ is given by \eq{thermal_beta} which shows how the position of 
the Coleman fixed point changes with $\tau$, see the empty circles on \fig{fig3}. For large
values of $\tau$, i.e., for large temperatures the phase with spontaneous symmetry 
breaking (SSB) is decreased. For $\tau \to \infty$ the SSB phase entirely disappears
and the SG model has only a symmetric phase. This is in agreement with the results 
of the thermal RG study of the $\phi^4$ polynomial field theory \cite{thermal_rg_qpt_cpt}.
Let us note that the expression \eq{thermal_beta} depends on the choice of the regulator.

%===============
\subsection{Phase diagram of the SG model at LPA} 
%===============
A quantum phase transition (QPT) is understood as a transition between different 
quantum phases and driven by quantum fluctuations contrary to a classical (thermal) 
phase transition (CTP) which is governed by thermal fluctuations. In case of the SG 
model the QPT is accessed by varying the  'quantum' parameter, i.e., the frequency 
$\beta^2$ (at a given temperature) while the CPT occurs by changing the temperature 
parameter $\tau$ (at a given frequency). The so called QPT-CPT phase diagram can be 
drawn where the ordered (SSB) and the disordered (symmetric) phases are separated by 
each other by a critical line given by $\beta^2_c (\tau)$, see e.g., equation \eq{thermal_beta} 
for the Litim regulator. 
In the limit $\tau \to \infty$ the Coleman-fixed point disappears, i.e., the critical frequency 
$\beta_c^2(\tau)$ tends to zero for $\tau \to \infty$.  However, one can show that the product, 
$\tau \beta_c^2(\tau)$ tends to a constant value. Thus, the vertical axis of the QPT-CPT diagram
is chosen to be $\tau \beta_c^2(\tau)$. 

\begin{figure}
\centering
\includegraphics[width=\linewidth]{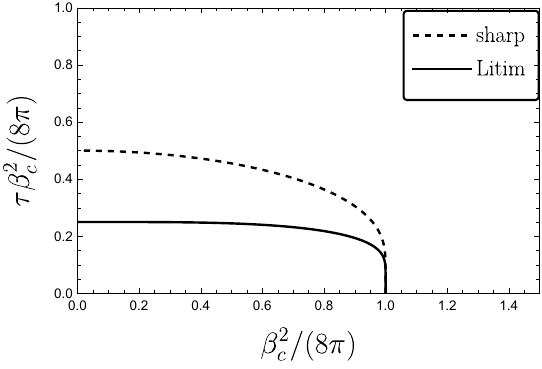}
\caption{
Phase diagram of the SG model at LPA with the sharp cutoff and 
the Litim regulators.
}
\label{fig4} 
\end{figure}

The critical line depends on the choice of the regulator function. 
On \fig{fig4} we compare the QPT-CPT diagrams, i.e., critical lines of the SG model 
obtained by the Litim and the sharp-cutoff regulators.
%
% Fig 4
%
It is clear that the two lines end in the same critical frequency for $\tau =0$,
which is $\beta^2_c (\tau=0) = 8\pi$ but differ from each other for $\tau \neq 0$.

\begin{figure}
\centering
\includegraphics[width=\linewidth]{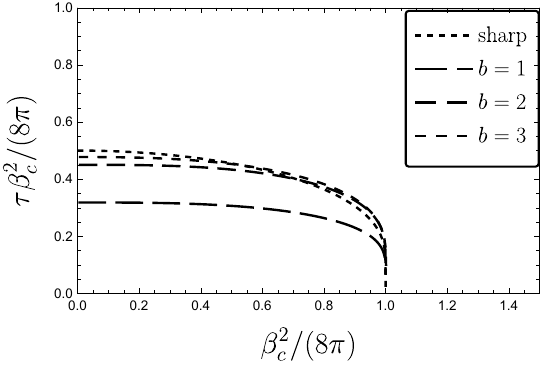}
\caption{
Phase diagram of the sine-Gordon model at LPA with the sharp cutoff and 
the power-law regulators where we used various values of the parameter $b$.
}
\label{fig5} 
\end{figure}

Thus, the phase diagram represents an excellent tool to consider the dependence
of the thermal RG equation on the specific choice of the regulator function. On \fig{fig5}
we compare the critical lines obtained by the sharp cutoff and the power-law regulator, 
where its zero-temperature (i.e., frequency-dependent) version is given by \eq{pow_reg}.
%
% Fig 5
%
The first observation is that all critical lines end in the same critical frequency 
$\beta^2_c (\tau=0) = 8\pi$ as expected. The second observation is that they 
differ from each other for non-zero temperatures, i.e., for $\tau \neq 0$. Although,
for large values of the parameter $b$ the critical line obtained by the power-law 
regulator almost identical to that of given by the sharp cutoff. This is in agreement 
with known results: the power-law regulator tends to the sharp cutoff for $b\to \infty$.

It is illustrative to compare the phase diagrams of the periodic SG model, \fig{fig4} and 
\fig{fig5} and that of obtained for the polynomial $\phi^4$ theory \cite{thermal_rg_qpt_cpt}.
The critical lines are qualitatively the same, however, there are differences.
In case of the $\phi^4$ theory \cite{thermal_rg_qpt_cpt}, critical lines obtained by various
regulators end at different quantum critical points which is not true for the SG model where
they all tends to $\beta^2_c (\tau=0) = 8\pi$. The reason is that the zero-temperature limit
has problems in $d\neq 2$ dimensions but in $d=2$, the flow equations linearised around 
the Gaussian fixed point have the same form at zero and in the limit of zero temperature.
Since the critical line of the SG model can be determined by these linearised flow equations,
regulator dependence is found only for $\tau \neq 0$ but no such dependence is allowed 
in the limit of $\tau \to 0$. Does it mean that the SG model suffers no problem of the zero
temperature limit? To answer this question let us investigate the thermal RG equations
at LPA' which is the topic of next section. 

%===============
\section{Thermal RG at LPA'} 
%===============
The functional RG study of the SG model \eq{sg} at higher orders of the gradient expansion 
has importance, see e.g., \cite{d2_sg_z,d4_sg_higher}. For example, in Ref.~\cite{d2_sg_z}
some important issues of conformal field theory is discussed including the field-dependent
wave function renormalization of the SG theory while in \cite{d4_sg_higher} the authors study
the four-dimensional SG model with higher derivatives and show that it could capture some 
of the qualitative features of the ultraviolet (UV) critical manifold of conformally reduced gravity.

In this section we perform the thermal RG study of the SG model in $d=2$ dimensions 
at LPA', i.e., with a field-independent wave function renormalization \eq{sg}. We follow 
Ref.~\cite{d_dim_sg} to summarise briefly the zero-temperature RG study of the SG model 
in $d=2$ dimensions.

The FRG method retains the reflection symmetry and the periodicity of the SG model, so 
the length of period and the frequency remains unchanged over the RG flow and the field 
can be rescaled as $\theta = \beta\phi$, so the inverse of the squared frequency appears 
in front of the kinetic term. Therefore, it can be seen as an RG scale-dependent wave function 
renormalization. Thus, the Fourier amplitude and the frequency $(u_k, \beta^2_k)$ at LPA'
are both considered as RG scale-dependent parameters. FRG flow equations for the 
Fourier amplitude and wave function renormalization are derived at LPA' level for arbitrary
dimension $d$, see Ref.~\cite{d_dim_sg} and read as follows,
\bea
\label{exact_u_rescaled}
k\partial_k u_k &=& \int _p \frac{k\partial_k \hat R_k}{u_k}
\left(\frac{\hat P-\sqrt{\hat P^2-u_k^2}}{\sqrt{\hat P^2-u_k^2}}\right),\\
\label{exact_z_rescaled}
k\partial_k \hat z_k &=& \int_p \frac{k\partial_k \hat R_k}{2}
\biggl[
\frac{-u_k^2 \hat P(\partial_{p^2} \hat P+\frac{2}{d}p^2\partial_{p^2}^2 \hat P)}
{[\hat P^2-u_k^2]^{5/2}} \nonumber \\
&+&\frac{u_k^2 p^2 (\partial_{p^2} \hat P)^2(4 \hat P^2+u_k^2)}
{d \, [\hat P^2- u_k^2]^{7/2}}
\biggr] ,
\eea
where we introduced rescaled quantities $\hat z_k = z_k/\beta^2$, 
$\hat R_k = R_k/\beta^2$ and $\hat P = \hat z_k p^2+ \hat R_k$.

The sharp cutoff-regulator cannot be applied beyond LPA which requires
derivatives of the regulator and this is problematic in the sharp cutoff case since 
it is non-differentiable and not continuous. The Litim-type regulator has a similar
problem, although it can be applied at LPA' but not beyond that. The power-law 
regulators have no such problems, it can be applied at any order of the gradient 
expansion and it was shown, see e.g.~\cite{d2_sg,d2_sg_prl,jpg_perturb_nonperturb} 
that it is a good choice for the RG study of the SG model. As a consequence, in the following we use 
\eq{pow_reg}.

%===============
\subsection{Thermal RG flow} 
%===============
In order to extend the zero-temperature RG flow equations \eq{exact_u_rescaled}
and \eq{exact_z_rescaled} to finite temperatures one has to replace one momentum
integral by the Matsubara summation \eq{matsubara} and replace $\hat P$ by its 
thermal extension $\hat P_T = \hat z_k (p^2 + \omega^2_n) + \hat R_k$
which results in
\bea
\label{thermal_exact_u_rescaled}
k\partial_k u_k &=& T \sum_{\omega_n} \int \frac{d^{d-1}p}{(2\pi)^{d-1}} 
\frac{k\partial_k \hat R_k}{u_k} \nonumber \\
&&\left(\frac{\hat P_T-\sqrt{\hat P_T^2-u_k^2}}{\sqrt{\hat P_T^2-u_k^2}}\right),\\
\label{thermal_exact_z_rescaled}
k\partial_k \hat z_k &=&T \sum_{\omega_n} \int \frac{d^{d-1}p}{(2\pi)^{d-1}}
\frac{k\partial_k \hat R_k}{2} \nonumber \\
&\biggl[&
\frac{-u_k^2 \hat P_T(\partial_{p^2} \hat P_T+ \frac{2}{d-1} p^2\partial_{p^2}^2 \hat P_T)}
{[\hat P_T^2-u_k^2]^{5/2}} \nonumber \\
&+& \frac{u_k^2 p^2 (\partial_{p^2} \hat P_T)^2(4 \hat P_T^2+u_k^2)}
{(d-1) \, [\hat P_T^2- u_k^2]^{7/2}}
\biggr] ,
\eea
and then one has to choose $d=2$ and relate the temperature parameter $T$ 
to the running RG scale $k$ as $T \equiv k_T = \tau k$, see \eq{relation_tau}. 

\begin{figure}
\centering
\includegraphics[width=\linewidth]{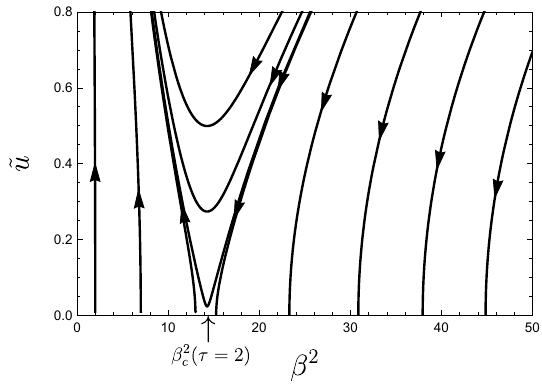}
\caption{
Thermal RG flow diagram of the sine-Gordon model in $d=2$ dimensions at LPA' 
for $\tau = 2$ where we used the power-law regulator with $b=1$. 
}
\label{fig6} 
\end{figure}

As a next step, the thermal RG flow equations  \eq{thermal_exact_u_rescaled} and 
\eq{thermal_exact_z_rescaled} in $d=2$ dimensions are expanded in Taylor series in 
the Fourier amplitude $u_k$. Keeping the leading order terms only one can plot the 
thermal RG flow diagram of the SG model at LPA', see \fig{fig6}.
%
% Fig 6
%
The RG trajectories are no longer vertical lines because of LPA'. The critical trajectory
which separates the two phases of the SG model runs into $\beta^2_c(\tau)$ which is 
the temperature-dependent critical frequency.

On \fig{fig6} one can observe the change in the critical frequency, i.e., $\beta^2_c(\tau)$
is smaller than $8\pi$. Thus, the SSB phase is decreased for larger values of the 
dimensionless parameter $\tau$ which plays the role of the temperature. For 
$\tau \to \infty$ the SSB phase disappears, like we have already shown it at LPA.

Although, the thermal RG flows at LPA and LPA' are similar to each other (at least 
the change of the critical frequency by $\tau$ is qualitatively the same) but the
function $\beta^2_c(\tau)$ at LPA and LPA' are different quantitatively.
This difference can be understand in terms of the QPT-CPT diagram. In particular
how to choose the "quantum parameter". In LPA the RG trajectories are vertical
lines, so,  separatrix is fully characterised by the value $\beta^2_c(\tau)$. However,
in LPA', RG trajectories are no longer straight vertical lines, so as the separatrix,
thus $\beta^2_c(\tau)$ is not a good choice for "quantum parameter". In this case
one has to take into account the angle of the separatrix compared to the vertical axis, 
which requires a new definition for the "quantum parameter", too. In this work we
do not pay attention to look for this appropriate modification of  the "quantum parameter"
and plot QPT-CPT diagrams only at LPA'.

%===============
\subsection{The zero-temperature limit} 
%===============
In this subsection we investigate the zero-temperature limit of the thermal RG equation
at LPA' by calculating the critical exponent $\nu$ of the two-dimensional SG model. Let us
first clarify that we calculate the critical exponent $\nu(\tau)$ of the QPT of the SG model 
at various (but fixed) values for the temperature parameter $\tau$. These QPTs are always 
infinite order, topological, i.e., KTB type phase transitions which are characterised by the 
exponential dependence of the correlation length $\xi$ on the inverse square-root of a
non-thermal parameter $t$,
\beq
\xi \propto \exp{[1/(\nu \sqrt{t})]}, \nonumber
\eeq
where $\nu$ is the corresponding critical exponent. The non-thermal parameter $t$ 
(which is analogue to the reduced temperature of a CPT) is constructed by the couplings
of the model, i.e., the specific value of the dimensionless Fourier amplitude $\tilde u^*$ 
where RG trajectories turn from decreasing (irrelevant) to increasing (relevant) ones. 
One finds the relation $t \propto \tilde u^{*2}$ \cite{d2_sg}.
The correlation length $\xi$ can be read off from the scale $k^*\sim 1/\xi$  where the RG 
trajectories show up their turning points \cite{d2_sg_prl}. Thus, by plotting $1/u^*$ as a 
function $\log k^*$, one finds a straight line and from its slope $\nu$ can be obtained. 

\begin{figure}
\centering
\includegraphics[width=\linewidth]{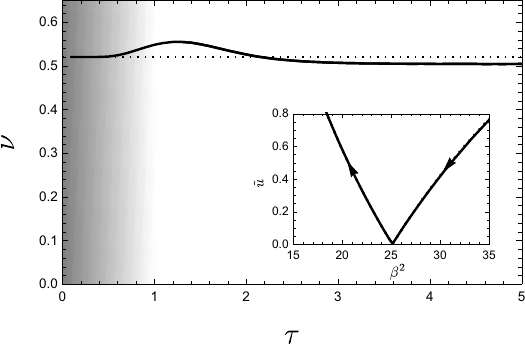}
\caption{
Critical exponent $\nu$ of the two-dimensional SG model obtained at LPA' by the 
linearised thermal RG flow equations with the power-law regulator with $b=1$. The 
shaded area stands for $\tau<1$. The dotted line shows the value of $\nu$ obtained
by the zero-temperature RG flow. The inset shows the flow diagram at $\tau=0$ dotted
and in the limit $\tau\to 0$ solid lines; practically these trajectories are the same.
}
\label{fig7} 
\end{figure}

On \fig{fig7} we show the temperature, i.e.,  $\tau$-dependence of the critical exponent 
$\nu(\tau)$ of the SG model obtained at LPA' by the linearised thermal RG flow equations 
with the power-law regulator with $b=1$.
%
% Fig 7
%

\begin{figure}
\centering
\includegraphics[width=\linewidth]{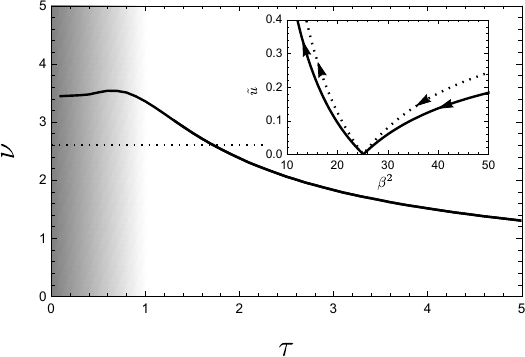}
\caption{
Same as \fig{fig7} but with $b=2$. The inset shows that RG trajectories obtained 
at $\tau=0$ (dotted lines) and in the limit $\tau\to 0$ (solid lines) are different which is
the reason why the critical exponent $\nu$ in the zero-temperature limit (solid line 
of the main figure) is different then its zero-temperature value (dotted line).
}
\label{fig8} 
\end{figure}

It is clear form \fig{fig8} that in the zero temperature limit, i.e., for $\tau \to 0$, the
critical exponent $\nu(\tau)$ reduces to that of obtained by the zero-temperature RG 
flow \cite{d2_sg_prl}, see the dotted line on \fig{fig7}. This suggests that the zero 
temperature limit of the thermal RG equation may suffer no problem in case of the 
SG model. 

However, \fig{fig8} which represents $\nu(\tau)$ obtained by using the power-law 
regulator with $b=2$, shows a different picture. 
%
% Fig 8
%
Indeed, the critical exponent $\nu(\tau)$ in the zero-temperature limit, i.e., for $\tau \to 0$ 
(solid line of the main figure) is different than its zero-temperature value (dotted line).
Thus, one can read off different conclusions form the zero-temperature limit of \fig{fig7} 
and \fig{fig8}. The insets of \fig{fig7} and \fig{fig8} show RG trajectories of the SG model 
obtained at $\tau =0$ (dotted lines) and in the limit $\tau\to 0$ (solid lines). RG trajectories 
of the inset of \fig{fig7} (solid and dotted lines) are practically the same, they overlap almost 
entirely, thus, result in the same critical exponent $\nu$ at $\tau =0$ and in the limit $\tau \to 0$. 
However, RG trajectories of the inset of \fig{fig8} (solid and dotted lines) are different, so, 
$\nu(\tau = 0)$ and $\nu(\tau \to 0)$ are different.

One can argue, that \fig{fig8} produces us more reliable results because it is known that 
the choice $b=2$ has the best convergence properties among all power-law type regulators. 
In order to support further this assumption one has to study the large-temperature limit which
is the topic of the next subsection.

%===============
\subsection{The large-temperature limit} 
%===============
It was already shown in the previous subsection that in the zero-temperature limit 
the critical exponent $\nu(\tau)$ tends to a constant (see \fig{fig7} and \fig{fig8})
independently of the choice of the regulator (both for $b=1$ and $b=2$).
However, this is not true for large temperatures. Indeed, in the limit of large temperatures, 
i.e., for $\tau \to \infty$, the function $\nu(\tau)$ tends to a constant on \fig{fig7} but
runs to zero on \fig{fig8}. In order to understand this qualitative difference one has
to recap some of the main results of \cite{thermal_rg_qpt_cpt}.

Indeed, the large temperature has been studied in Ref.~\cite{thermal_rg_qpt_cpt} in 
case of the $\phi^4$ model: $\nu(\tau \to \infty)$ was found to be constant identical 
to that of obtained at zero temperature, i.e,  $\nu(\tau \to \infty) = \nu(\tau=0)$. It was 
argued in Ref.~\cite{thermal_rg_qpt_cpt} that the duality of the Ising spin model and 
the $\phi^4$ quantum field theory was responsible for this behaviour. It is known that 
the classical (not quantum) Ising model and the quantum (no thermal) $\phi^4$ theory 
are in the same universality class. In addition to that, it is also known that the critical 
exponents of the Ising model do not change over the critical line of the QPT-CPT
diagram (they have a discontinuity at the very and of the curve at the quantum critical
point only), thus, it is reasonable to assume that the Ising and $\phi^4$ models are 
dual to each other over the whole critical line (except at their endpoints).

Let us consider the duality between the XY spin model and the SG theory.
It is known that the classical (no quantum) XY spin model is dual to the quantum
(no thermal) SG theory. However, it is not necessarily true if one compares them 
over the critical line. Indeed, it is known that the transverse field (i.e., the quantum) 
XY model has a different phase structure with different critical exponents compared
to the classical XY model. Since the thermal SG model has only KTB type phase
structure (with no new phases), thus, one expects that the XY and SG models are
NOT dual to each other over the critical line. Therefore, there is no need for the SG 
model to have a constant critical exponent over the whole critical line.

%===============
\section{Analogy with asymptotically safe gravity}
\label{sec:analogy}
 %===============
 
We now return to the analogy outlined in the Introduction and
compare the thermal RG flow of the SG model with that of AS
quantum gravity \cite{thermal_rg_as_gravity,plb_new}. The comparison concerns the
structure of the RG flows at fixed $\tau$, not a mapping between the
two theories.
 
%===============
\subsection{Change of the infrared regime in the SG model}
%===============

At LPA in $d=2$, the linearised thermal flow of the Fourier
amplitude can be written for any of the regulators considered as
\begin{equation}
k\partial_k \tilde u_k =
2\left(\frac{\beta^2}{\beta_c^2(\tau)}-1\right)\tilde u_k ,
\label{eq:lin_general}
\end{equation}
so that
$\tilde u_k \propto k^{-2[1-\beta^2/\beta_c^2(\tau)]}$.
The regulator enters only through $\beta_c^2(\tau)$, which is given
by \eqref{thermal_beta} for the Litim regulator, while for the sharp cutoff
one gets \begin{equation}
\beta_c^2(\tau) = 8\pi \tanh\left(\frac{1}{2\tau}\right).
\label{eq:sharp_bc}
\end{equation}
In both cases $\beta_c^2(\tau)$ decreases monotonically from $8\pi$
to zero. Hence, for every $0<\beta^2<8\pi$ there is a single, finite
$\tau_c$ defined by $\beta_c^2(\tau_c)=\beta^2$. For the sharp
cutoff,
\begin{equation}
\tau_c = \frac{1}{2\,\mathrm{artanh}\left(\beta^2/8\pi\right)} .
\label{eq:tauc}
\end{equation}
For $\tau<\tau_c$ the Fourier amplitude is relevant and the model is
in its massive phase. For $\tau>\tau_c$ it is irrelevant and the flow
runs to the line of massless Gaussian fixed points. At LPA$'$ the
same mechanism appears as a shift of the separatrix in the
$(\beta^2,\tilde u)$ plane, see  \fig{fig6}. Thus, a
change of $\tau$ alone can move given initial couplings from one
infrared regime to the other.
 
%=============== 
\subsection{Comparison with the sign change of $\Lambda$}
%===============

In the thermal RG study of AS quantum gravity, the infrared value of
the cosmological constant has been proposed to positive for small and negative for
large $\tau$ \cite{thermal_rg_as_gravity,plb_new}. The parallel with the SG model is
summarised in Table~\ref{tab:analogy}. In both cases $\tau$ is the
control parameter, and the two regimes are identified by the
infrared behaviour of the RG trajectories.
 
\begin{table}[b]
\caption{Fixed-$\tau$ RG flow of the SG model and of AS gravity.}
\label{tab:analogy}
\begin{ruledtabular}
\begin{tabular}{lll}
 & SG ($d=2$) & AS gravity \\
\hline
Control parameter & $\tau$ & $\tau$ \\
Indicator & IR scaling of $\tilde u_k$ & sign of IR $\Lambda$ \\
Small $\tau$ & massive & $\Lambda>0$ \\
Large $\tau$ & massless & $\Lambda<0$ \\
Transition & infinite order & not established \\
\end{tabular}
\end{ruledtabular}
\end{table}

The two cases also share the feature that a conventional Landau
description is not the natural one. In gravity, the action is
diffeomorphism invariant for both signs of the cosmological constant.
What changes is the isometry group of the maximally symmetric vacuum
solution, which is $SO(4,1)$ for de Sitter and $SO(3,2)$ for anti-de
Sitter space-time in four dimensions. Neither group is a subgroup of
the other, so this is not a pattern of spontaneous symmetry breaking.
 
For the SG model the statement can be formulated as follows. In the
equivalent XY description, the continuous symmetry is unbroken in
both phases, which differ by the binding or unbinding of vortices \cite{ktb1,ktb2}.
In terms of a non-compact field $\phi$ \cite{compact}, in the SG the
discrete symmetry $\phi\to\phi+2\pi/\beta$ is spontaneously broken in
the massive phase and restored in the massless one. The analogy
therefore refers to the absence of a broken continuous symmetry, and
not to the absence of any symmetry breaking.
 
%=============== 
\subsection{Discussion}
%===============

The SG model indicates which features of this scenario are robust
within the fixed-$\tau$ scheme. The existence of $\tau_c$ does not
depend on the regulators considered here, but its value does. For
small $\beta^2$, one finds $\tau_c\simeq 2\pi/\beta^2$ for the Litim
regulator and $\tau_c\simeq 4\pi/\beta^2$ for the sharp cutoff, i.e.,
differing by a factor of two. By analogy, one may expect the
occurrence of the sign change in gravity to be more reliable than the
value of $\tau$ at which it takes place.
 
The analogy has clear limits. First, the SG transition is of infinite
order, with a correlation length that diverges as the transition is
approached from the massive phase. No corresponding statement has
been established for the cosmological constant, whose change of sign
need not be a phase transition. Second, $\beta_c^2(\tau)$ follows from
the flow linearised around the Gaussian fixed point, whereas the
infrared value of $\Lambda$ depends on the full trajectory. Third,
the transition at $\tau_c$ is a property of the flow at fixed $\tau$.
The SG results therefore illustrate the mechanism behind the thermal 
RG scenario, but of course do not constitute independent
evidence for a sign change of $\Lambda$.

%===============
\section{Conclusions}
%===============
In this work, we studied the two-dimensional sine-Gordon (SG) model at fixed dimensionless
temperature
$\tau = T/k$ and discussed what in relation to the sign-switching $\Lambda_s$ 
cosmology. The link between the two is the modified thermal RG approach of 
Refs.~\cite{thermal_rg_cosmo,thermal_rg_as_gravity,thermal_rg_qpt_cpt,plb_new}, where the 
temperature parameter is related to the running RG scale, $T \equiv k_T = \tau k$, and $\tau$ 
is kept constant over the RG flow. Applied to AS quantum gravity, this approach results in a 
cosmological constant which is positive for small and negative for large $\tau$ 
\cite{thermal_rg_as_gravity,plb_new}, and it has been proposed as a possible origin of the 
sign switch which is postulated in the $\Lambda_s$CDM model. Our goal was to test the same 
approach on a model whose zero-temperature phase structure is well known.

At LPA, we have found that the critical frequency decreases from $\beta_c^2(\tau=0) = 8\pi$ 
to zero for $\tau \to \infty$. Thus, for every $0<\beta^2<8\pi$ there is a finite $\tau_c$ 
where the SG model changes from its massive to its massless phase. The limit $\tau \to 0$ 
reproduces the known critical frequency $\beta_c^2 = 8\pi$ for all regulators considered, in 
contrast to the $\phi^4$ model, where the endpoint of the critical line depends on the 
regulator \cite{thermal_rg_qpt_cpt}. The reason is that in $d=2$ dimensions the linearised 
thermal RG equation has the correct zero-temperature limit. For $\tau \neq 0$, however, the 
critical line, and consequently the value of $\tau_c$, depends on the regulator.

At LPA', the position of the separatrix changes with $\tau$ in a similar manner, but the 
critical exponent $\nu(\tau)$ is more sensitive to the choice of the regulator. For the 
power-law regulator with $b=1$, the zero-temperature value of $\nu$ is recovered in the limit 
$\tau \to 0$ and $\nu(\tau)$ tends to a constant for large $\tau$. For $b=2$, the 
zero-temperature value is not recovered and $\nu(\tau)$ decreases towards zero for large 
$\tau$. Therefore, the correct zero-temperature limit found for the critical frequency does 
not extend to $\nu$ in general, and the $\tau$-dependence of $\nu$ requires further 
investigations.

These results suggest an analogy with the sign-switching $\Lambda_s$ cosmology. In the SG 
model as well as in AS quantum gravity, changing $\tau$ alone can move the theory from one 
infrared regime to another. In the SG model the two regimes are the massive and the massless 
phases, while in AS gravity they are distinguished by the sign of the infrared cosmological 
constant. The SG model indicates that the existence of such a change is more robust than the 
value of $\tau$ at which it takes place, since only the latter was found to depend on the 
regulator.

The analogy concerns the structure of the RG flows at fixed $\tau$ and it is not a mapping 
between the two theories. In order to possibly connect the thermal RG approach to the 
$\Lambda_s$CDM model, one has to relate $\tau$ to the thermodynamic temperature of the 
universe, and thus to the redshift $z_\dagger$. This is an important task for future work.

The SG model thus provides a controlled example in which changing $\tau$ alone moves a theory 
between two infrared regimes, as in the thermal RG scenario for the sign change of the cosmological
constant, although the value of $\tau$ at which this happens depends on the regulator. Given the 
activity on different variants of $\Lambda_s$ cosmology, we think that to have simple models
in which mechanisms of them can be investigated can provide further information for the derivation
of even more realistic models.

%===============
\section*{Acknowledgements} 
%===============
Discussions with N. Defenu and M. Kormos are gratefully acknowledged.
The support for the CNR/MTA Italy-Hungary 2023-2025 Joint Project 
"Effects of strong correlations in interacting many-body systems and 
quantum circuits" are gratefully acknowledged. Supported by the University of 
Debrecen Program for Scientific Publication.

\appendix
%%%%%%%%%%%%%%%%%
\section{Thermal phase transitions of the $\phi^4$ model in $d=2$ dimensions}
\label{app}
\begin{figure}
\centering
\includegraphics[width=\linewidth]{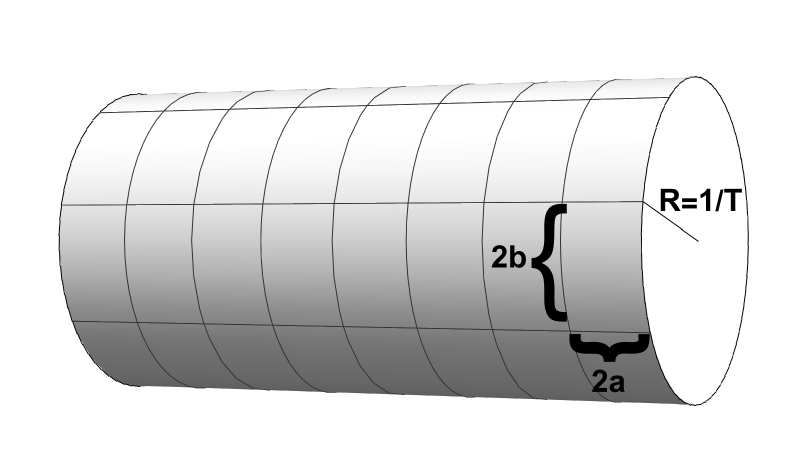}
\caption{
Fixed-$T$ thermal RG approach means fixed radius R which does not scale by RG 
transformations. In $d=2$ (Euclidean) dimensions this results in an essential 1-dimensional 
space-time geometry where phase transitions are not allowed.
}
\label{fig9} 
\end{figure}

\begin{figure}
\centering
\includegraphics[width=\linewidth]{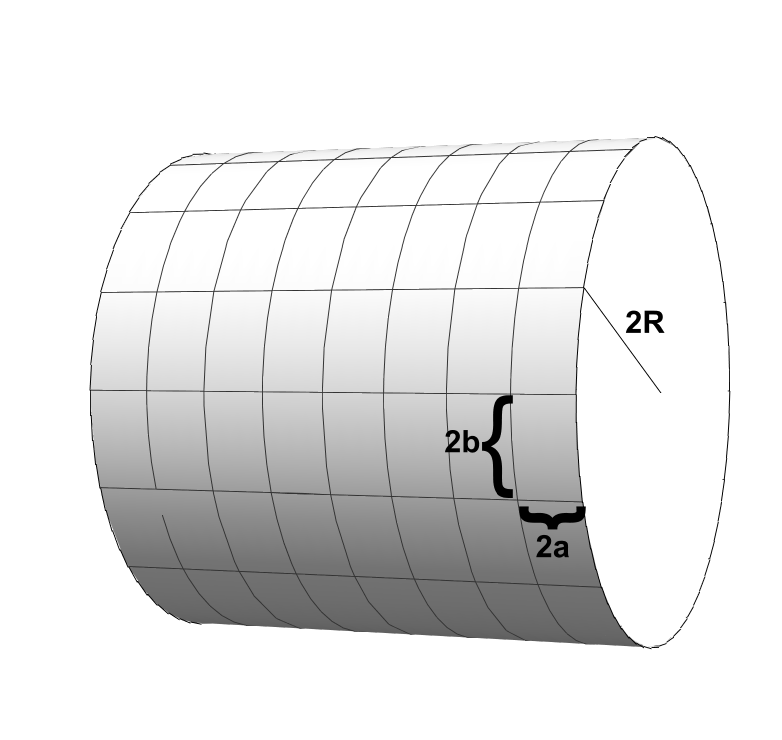}
\caption{
In the fixed-$\tau$ thermal RG approach the radius R is increased in every RG blocking step tending
to infinity when the running RG scale $k$ goes to zero. Thus, in the thermodynamical limit ($k\to 0$)
in $d=2$ (Euclidean) dimensions the space-time becomes 2-dimensional which allows phase 
transitions even at finite temperature.
}
\label{fig10} 
\end{figure}

%%%%%%%%%%%%%%%%%
In this appendix, for sake of completeness,
we compare the fixed-$T$ and the fixed-$\tau$ thermal FRG methods 
to each other and their relation to the existence or non-existence of dimensional reduction
focusing on the special case of $d=2$ dimensions. We argued in the main text that the 
fixed-$T$ approach results in fixed radius ($T=1/R$) which does not scale by RG 
transformations, see \fig{fig9}.
%
% Fig 9
%
While in the fixed-$\tau$ approach the radius is increased in every RG blocking step and tends to
infinity in the thermodynamical limit i.e., when the running RG scale $k$ goes to zero, see \fig{fig10}.
%
% Fig 10
%
Therefore, in $d=2$ dimensions the two different thermal RG approach result in different 
space-time geometry: fixed-$T$ remains 1-dimensional (suffers from dimensional reduction) 
while fixed-$\tau$ becomes 2-dimensional (with no dimensional reduction) in the limit $k\to 0$. 
This has serious consequences on the phase structure of any QFT in $d=2$ dimensions:
in the fixed-$T$ approach one expects a single phase while in the fixed-$\tau$ one can find
phase transitions. Let us demonstrate this by considering the thermal behaviour of the 
$\phi^4$ QFT in $d=2$ dimensions which is given by
\beq
S = \int_0^{R} dt \int d^{d-1}x \left( \frac{1}{2}(\partial \phi)^2 +  \frac{1}{2} g_2 \phi^2 + \frac{1}{4!} g_4 \phi^4 \right).
\eeq

It is known that the partition function of the classical Ising model and the generating functional 
of the zero-temperature $\phi^4$ QFT can be mapped onto each other, so they belong to the same 
universality class. It is also known that the critical behaviour of the transverse field (i.e., quantum) 
Ising model,
\beq
H = - J \left(\sum_{i,j} Z_i Z_J + h \sum_{j} X_j \right)
\eeq
is identical to that of the classical Ising model except the singular point of the vanishing 
temperature \cite{eliott} which was proven in $d=2$ dimensions, too. Thus, one expects phase 
transitions of the $\phi^4$ QFT at finite-temperatures in $d=2$ dimensions with identical 
critical behaviour to the transverse field Ising model. 

\begin{figure}
\centering
\includegraphics[width=\linewidth]{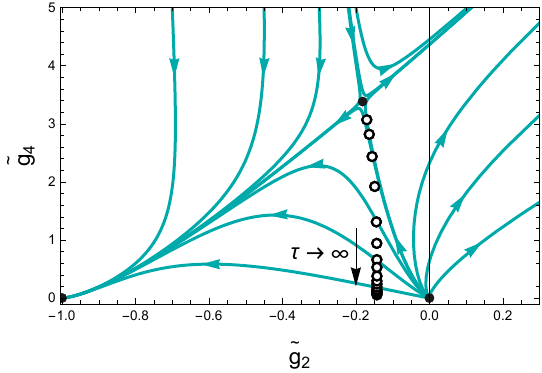}
\caption{
Full circles show the dependence of the Wilson-Fisher fixed point on the dimensionless temperature $\tau$.
They demonstrate the existence of phase transitions of the $\phi^4$ model at finite temperature in $d=2$ 
dimensions.
}
\label{fig11} 
\end{figure}

In \fig{fig11} we show that the $\phi^4$ QFT undergoes phase transitions at finite temperature
in $d=2$ dimensions if the fixed-$\tau$ thermal RG approach has been used.
%
% Fig 11
%
For more details (thermal critical exponents, QPT-CPT diagrams, higher dimensions etc) we refer 
to \cite{thermal_rg_qpt_cpt} where a detailed comparison of the transverse field Ising model 
and the finite-temperature $\phi^4$ QFT has been presented.

%==================

\end{document}